\documentclass[10pt,journal]{ieeeconf_hyper}

\IEEEoverridecommandlockouts             
\usepackage{inputenc}
\usepackage{amsmath,amssymb,amsfonts,balance}
\usepackage{graphicx,epsfig,float}
\usepackage{psfrag}
\usepackage{textcomp}
\usepackage{rotate}
\usepackage{color}
\usepackage{mathptmx} % assumes new font selection scheme installed
\usepackage{times} % assumes new font selection scheme installed

\usepackage{xcolor}
\usepackage{units}

\usepackage{accents}

\renewcommand{\dot}[1]{%
  \accentset{%
    \raisebox{0.20ex}{\scalebox{1.0}{\textbf{.}}}%
  }{#1}%
}

\usepackage[colorlinks=true, linkcolor=blue, citecolor=green, urlcolor=red]{hyperref}

\newcommand{\Rf}{{\mathbb R}}

\newcommand{\Kn}{{\mathbb K}}

\newtheorem{theorem}{Theorem}
\newtheorem{corollary}{Corollary}

\title{Householder-Based Design of Multivariable Super-Twisting Algorithm}

\author{Eduardo Vieira Le\~ao Nunes$^{1}$, Liu Hsu$^{1}$ %
\thanks{*This work was supported in part by Capes/Brazil, under Grant Finance Code 001, FAPERJ/Rio de Janeiro, under grant E-26/204.669/2024, and CNPq/Brazil}
\thanks{$^{1}$ Eduardo Vieira Le\~ao Nunes and Liu Hsu are with the Department of Electrical Engineering, COPPE, Federal University of Rio de Janeiro, RJ-Brazil {\tt\small [eduardo.nunes,lhsu]@coppe.ufrj.br}}%
}

\begin{document}

\maketitle
\thispagestyle{empty}
\pagestyle{empty}

\begin{abstract}

Robust tuning of the Multivariable Super-Twisting Algorithm (MSTA) is particularly challenging when full-matrix gains are designed for systems with an uncertain input matrix. Existing LMI-based conditions can be overly conservative, resulting in gains larger than needed and even failing to find feasible solutions. This paper develops improved Linear Matrix Inequality (LMI) conditions for robust gain synthesis of the generalized Multivariable Super-Twisting Algorithm applied to uncertain linear systems. The Lyapunov derivative is decomposed according to the constant and state-dependent components of the MSTA scaling function, with each contribution bounded separately. The proposed Householder-based design (HBD) tightens the stability conditions while preserving the LMI framework. The new conditions are proven to dominate the existing ones and can recover feasibility where the latter fail.
An additional linear state-feedback term provides further design flexibility. Numerical results show substantial reductions in guaranteed-cost bounds and control gain magnitudes. An application to an underwater vehicle with uncertain thruster effectiveness further illustrates the design's improved feasibility and its ability to reduce actuator demands.

\end{abstract}

\begin{keywords}
Super-Twisting Algorithm, Householder Matrix, Multivariable Systems, Uncertain Input Matrix, LMI Design 
\end{keywords}

\begingroup
\renewcommand{\thefootnote}{}
\footnotetext[0]{%
\textbf{Abbreviations:}
HOSM, Higher Order Sliding Mode;
SMC, Sliding Mode Control;
STA, Super-Twisting Algorithm;
LMI, Linear Matrix Inequality;
MIMO, Multi-Input Multi-Output;
MSTA, Multivariable Super-Twisting Algorithm.}
\endgroup

\section{Introduction}

Sliding Mode Control (SMC) is a well-established robust control technique due to its ability to reject matched disturbances and uncertainties. However, the discontinuous nature of conventional SMC can lead to undesirable high-frequency oscillations known as the chattering phenomenon \cite{U:1992,SEFL:2014}. Higher-Order Sliding Mode (HOSM) techniques have been developed to mitigate this problem while preserving robustness and finite-time convergence properties. 

Among second-order sliding mode techniques, the Super-Twisting Algorithm (STA), proposed in \cite{Levant:1993}, is particularly attractive because it provides a continuous control signal and does not require the derivative of the sliding variable to be implemented. An important development was introduced in \cite{Moreno:2009}, where a suitable nonlinear state transformation enabled the application of linear-systems analysis tools to the inherently nonlinear generalized STA.

Despite these advances, the conservatism of sufficient stability conditions remains an important issue in STA design. In \cite{SeeberHorn2019}, tighter reaching-time estimates were obtained by optimizing over a family of quadratic Lyapunov functions, whereas less conservative convergence conditions for the STA with uncertain input gain were established in \cite{CMGP:2022}, allowing smaller control gains. These results illustrate how improvements in stability analysis can lead to more accurate performance guarantees and less restrictive gain design. This issue is particularly relevant to LMI-based design, where conservative matrix inequality bounds may restrict the admissible solutions and compromise the effectiveness of the resulting optimization procedures.

Extending sliding mode control to Multi-Input Multi-Output (MIMO) systems presents significant challenges, particularly when uncertainties in the input matrix and strong coupling between control channels are present. 
To address these issues, recent research has explored a variety of methods, such as employing homogeneous Control Lyapunov Functions for high-order sliding mode control \cite{MorenoMercado2026} and developing LMI-based synthesis approaches for MIMO relay Variable Structure Control and Unit Vector Control \cite{CoutinhoEtAl2026,GNH:2026IJRNC}.

The non-decoupled multivariable Super-Twisting structure underlying the present work was initially proposed in \cite{NE:2014}. The approach is based on unit vector control, and finite-time stability was established through a Lyapunov-based analysis. Subsequently, sufficient stability conditions for uncertain input matrices were established under symmetry and positive-definiteness assumptions in \cite{VNH:2016}, with an extension to mildly asymmetric cases in \cite{KNH:2019}.
More general formulations were investigated in \cite{MROF:2022}, allowing time- and state-dependent input matrices and perturbations under restrictive assumptions, while adopting scalar control gains. More recently, a passivity-based approach was developed in \cite{MGM:2024} for a different multivariable STA formulation, employing componentwise scalar STAs and establishing stability conditions for full-matrix gains.

Following the LMI-based design perspective, a systematic method for the robust synthesis of full-matrix MSTA gains under uncertain input matrices was proposed in \cite{GNH:2024}. This result was extended to uncertain linear systems in \cite{NGH:2024} and subsequently to systems in regular form, including internal dynamics, in \cite{GNH:2026}. These contributions established systematic procedures for minimizing guaranteed performance costs under convex-bounded parameter uncertainties. However, the conservatism introduced by certain estimates in the Lyapunov analysis may compromise the effectiveness of the resulting optimization. 

A key contribution of this paper is to separate two terms in the Lyapunov derivative that earlier formulations treat together.
In \cite{NGH:2024}, a single matrix bound is multiplied by the full scalar function that defines the generalized MSTA. Here, we separate the terms weighted by the constant and state-dependent components of this function, hereafter referred to as the linear and nonlinear contributions, respectively, before deriving a matrix bound for each. The proposed Householder-based design (HBD) exploits the structure of the projection-dependent terms, yielding the orthogonal Householder matrix for the nonlinear contribution and a norm-bounded matrix for the linear contribution. Furthermore,  part of the linear dynamics is preserved, making it possible to exploit its structure. The novel approach leads to tighter stability conditions while preserving the LMI-based framework for robust gain synthesis. The proposed control law also includes an additional linear state-feedback term with gain $K_L$, selected in a separate convex design step.

The main theoretical result analytically establishes that the proposed matrix inequalities are less conservative than the corresponding condition in \cite{NGH:2024}. For the same MSTA gains and Lyapunov matrix, we prove that the bound on the linear contribution is strictly tighter, while the bound on the nonlinear contribution is no larger. This reduction in conservatism holds even with $K_L=0$, when the proposed control law coincides with the original MSTA control law. Consequently, the proposed conditions preserve every guaranteed-cost bound certified by the earlier formulation and may also admit designs with smaller gains and substantially lower guaranteed-cost bounds.

The effectiveness of the proposed approach is illustrated through two examples. In the first, the new formulation achieves a substantially lower guaranteed-cost bound and smaller norms of both MSTA gain matrices under the same design settings as in \cite{NGH:2024}. The second example considers the ODIN underwater vehicle with uncertain thruster effectiveness. Even with $K_L=0$, the proposed conditions yield a common set of robust gains over the entire considered uncertainty range, for which the previous LMI formulations are infeasible. With the additional linear feedback implemented in an inner loop, the initial thrust commands remain within the actuator limits at all simulated vertices.

\subsection{Preliminaries}

The symbols $\mathbb{R}$, $\mathbb{R}_+$, and $\mathbb{N}$ denote the sets of real numbers, nonnegative real numbers, and natural numbers, respectively. For a positive integer $N$, the symbol $\Kn$ denotes the set $\Kn=\{1,\ldots,N\}$. For symmetric matrices $X$ and $Y$ of the same size, $X>Y$ means that $X-Y$ is positive definite, and $X\geq Y$ means that $X-Y$ is positive semidefinite. In a symmetric block matrix, $(\bullet)$ denotes the transpose of the corresponding off-diagonal block. The symbol $\|\cdot\|$ denotes the Euclidean norm for real vectors and the induced matrix norm for real matrices. The unit simplex is $\Lambda=\{\lambda\in\mathbb{R}_+^N \mid \sum_{i=1}^N\lambda_i=1\}$. The convex hull of matrices $B_i$, $i\in\Kn$, of the same size, is denoted by $\operatorname{co}\{B_i\}_{i\in\Kn}$. The matrix $I_n$ denotes the $n\times n$ identity matrix. Solutions of discontinuous differential equations are understood in the sense of Filippov~\cite{F:88}.

\section{Problem statement}

Consider the uncertain MIMO system 
\begin{equation}
	\label{eq:main_system}
	\begin{aligned}
		\dot \sigma & =  H \sigma +  B u + f(t)
	\end{aligned}
\end{equation}
where $\sigma \in \mathbb{R}^n$ is the state, $u \in \mathbb{R}^m$ is the control input, $H \in \mathbb{R}^{n \times n}$ and $B \in \Rf^{n \times m}$  are uncertain constant matrices, and $f: \Rf_+ \to \Rf^n$ is an uncertain exogenous disturbance. We consider
$n \leq m$ and adopt the following assumptions.
\begin{description}
\item[(A1)] The uncertain pair $(H,B)$ belongs to the compact convex polytope $\mathbb{M} = \text{co} \{ (H, \, B)_i \}_{i \in \mathbb{K}}$. Equivalently, 
\[ (H,B) = \sum_{i =1}^{N} \lambda_i (H_i, \, B_i), \quad \lambda \in \Lambda  \]

\item[(A2)] Every admissible input matrix has full row rank, that is, $\operatorname {rank}(B) \!=\! n, \forall B \! \in \! {\mathbb{B}}$, where ${\mathbb{B}} \!=\! \text{co} \{ B_i \}_{i \! \in \! \mathbb{K}}$.

\item[(A3)] The disturbance $f(t)$ is continuously differentiable and satisfies
\begin{equation}
\label{eq:dotf_bound}
\| \dot{f}(t) \| \leq \delta, \quad \forall t \geq 0
\end{equation}
for some $\delta > 0$, whose admissible value will be characterized by the control design. 
\end{description}

Assumption (A1) characterizes the model uncertainty through a compact convex polytope whose vertices are the admissible pairs $(H_i,B_i)$. The use of a common set of convex coefficients preserves the dependence between the uncertainties affecting the state and input matrices and, at the same time, provides a convenient framework for deriving robust conditions that can be verified at the vertices of the polytope. Assumption (A2) ensures full actuation for all admissible input matrices. Assumption (A3) defines the admissible disturbance class consistently with the super-twisting framework \cite{GNH:2024}

As in \cite{NGH:2024}, the MSTA generalization considered here is based on the following scalar function  
\begin{align} \label{eq:csigma}
c(\sigma) = \frac{1}{\sqrt{\|\sigma\|}}  + \alpha ~:~\mathbb{R}^n\setminus\{0\} \rightarrow \mathbb{R}_+, \ \ \ \alpha > 0 
\end{align}

To facilitate the handling of the linear dynamics, we introduce an additional linear state-feedback term. The resulting control law is given by
\begin{align}
\label{eq:control} 	u &=  K_1 \left( \frac{\sigma}{\sqrt{\|\sigma\|}}  + \alpha \sigma \right)  + K_L \sigma + K_2 \eta 
\\
\label{eq:eta} \dot \eta &  = \frac{\sigma}{\|\sigma\|} + 2 \alpha \frac{\sigma}{\sqrt{\|\sigma\|}} + \alpha^2 \sigma 
\end{align}
where $\eta \in \mathbb{R}^n$ is the integral action, $K_1, K_2 \in \mathbb{R}^{m \times n}$, are generalized MSTA control gains, and $K_L$ is a linear state-feedback gain.
Using \eqref{eq:csigma} and substituting \eqref{eq:control}--\eqref{eq:eta} into \eqref{eq:main_system} the closed-loop system can be expressed as
\begin{align}
\label{eq:dot_sigma}  \dot \sigma & =  H_L \sigma + c(\sigma) B K_1 \sigma  + B K_2 \eta  + f(t)  \\
\label{eq:dot_eta}  \dot \eta & = c(\sigma)^2 \sigma  
\end{align}
where $H_L = H+BK_L$. The proposed method allows two alternative design strategies. The first exploits potentially stabilizing contributions of the linear dynamics explicitly retained in the stability conditions, possibly without introducing the auxiliary feedback gain, i.e., by setting $K_L=0$. The second determines $K_L$ by minimizing the norm of $H_L=H+BK_L$, thereby reducing the norm-dependent terms in the stability conditions, even at the expense of attenuating favorable contributions of $H$. The most advantageous strategy depends on the system under consideration. In this work, the second strategy is implemented through the following convex optimization problem:
\begin{equation}
\label{eq:HL}
	\inf_{\upsilon,K_L} \left\{  \upsilon: \left[ \begin{array}{cc}
		\upsilon I_n & \bullet  \\ H_i + B_i K_L & I_n  
	\end{array}\right] \geq 0,\quad i\in\mathbb{K} \right\}  
\end{equation}
For known system matrices, the full row rank of $B$ allows the linear dynamics to be completely canceled by choosing $ K_L = - B^{\dagger} H$ which yields $H_L = 0$.

In the next section, we first derive the global finite-time stability conditions for known system matrices. The resulting conditions are then naturally extended to polytopic uncertainties, since the system matrices appear linearly in these conditions.

\section{Matrix Inequalities and Global Stability Conditions} 

Following \cite{GNH:2024}, assume that $BK_2\in\mathbb{R}^{n\times n}$  is nonsingular and define  
\begin{equation} \label{eq:z}
z = \eta +  (B K_2)^{-1} f
\end{equation}
Then, the closed-loop dynamics can be written as
\begin{align*}
%\label{eq:dot_sigma} 
\dot \sigma & = H_L \sigma + c(\sigma) B K_1 \sigma  + B K_2 z,    \\
%\label{eq:dot_z} 
\dot z & = c(\sigma)^2 \sigma  +  \bigg( \frac{1}{\sqrt{\| \sigma \| }} \bigg) w,
\end{align*}
where $w(t) \!=\! \sqrt{\| \sigma \| } (BK_2)^{-1} \dot f(t)$. 

From Assumption (A3), if inequality \eqref{eq:dotf_bound} is satisfied for
$ \delta \! = \! \|(BK_2)^{-1}\|^{-1}\gamma^{-1}$, then $
w^Tw \! \leq \!  \| \sigma \| \gamma^{-2}$. 
Defining the state variable as 
\begin{equation*}
%	\label{eq11}
	x = \left[ \begin{array}{c}  \sigma \\ z \end{array}  \right] \in \Rf^{2n}, 	
\end{equation*}
the closed-loop system can be written in the compact form
\begin{align}
	\label{eq:dot_x}  \dot x =  G_0^T H_L G_0 x + L(\sigma) A_K R(\sigma) x +  \bigg( \frac{1}{\sqrt{\| \sigma \| }} \bigg) F_0 w 
\end{align}
where $L(\sigma) = {\textrm{diag} }(I_n,c(\sigma)I_n )$, $R(\sigma) = {\textrm{diag}}(c(\sigma) I_n,I_n)$ are diagonal matrices well defined for all $\sigma \neq 0$, $G_0 = [I_n~0]  \in \Rf^{n \times 2n}$, $F_0 = [0~I_n]^T \in \Rf^{2n \times n}$ and
\begin{align}
\label{eq:AK} A_K  = \left [ \begin{array}{cc} BK_1 & BK_2 \\  I_n & 0  \end{array} \right ]
\end{align}
from which, as expected, the equality $A_K =A_0 + B_0 K$ is established by denoting
\begin{align*}
%	\label{eq15}  
A_0 \!=\! \left [ \begin{array}{cc} 0 & 0 \\ I_n & 0 \end{array} \right ],~B_0 \!=\! \left [ \begin{array}{c} B \\ 0  \end{array} \right ],~K \!=\! \left [ \begin{array}{cc} K_1 & K_2 \end{array} \right ]
\end{align*}
Solutions of \eqref{eq:dot_x} are understood in the Filippov sense \cite{F:88}.

As in \cite{NGH:2024}, we consider the same controlled output variable $ \xi \! = \! C_K R (\sigma) x$, where $C_K \!=\! C \!+\! D K \!\in\! \mathbb{R}^{q \times 2n}$.  Furthermore, for orthogonal weighting matrices $C \!\in\! \Rf^{q \!\times\! 2n}$ and $D \!\in\! \Rf^{q \! \times \! m}$, the state transient and the generalized MSTA control effort contribute additively to the cost. Thus, $C^TC$ and $D^TD$ weight the transient response and the generalized MSTA control effort, respectively.

The main goal is to solve the guaranteed cost control problem associated with
\begin{equation*} 
%\label{eq16}
	\inf_K  \sup_{ \|w\|^2 \leq \| \sigma \| \gamma^{-2}  } \int_0^\infty \xi^T W(\sigma) \xi dt  
\end{equation*}
where  $ W(\sigma) =  c(\sigma) I_q$ is a well-defined positive definite matrix function of appropriate dimensions, for all $\sigma \neq 0$. 
Let $w_o$ denote the scaled disturbance used in \cite{NGH:2024}.
For $\sigma\ne0$, the two disturbance variables satisfy
\[
w_o=\rho_\sigma w,
\]
where $\rho_\sigma  = 1 / \big ( c(\sigma)\sqrt{\|\sigma\|} \big ) \in (0, 1]$. Thus,  \[ c(\sigma)w_o= \frac{w}{\sqrt{\|\sigma\|}} =(BK_2)^{-1}\dot f \,. \]
Since $\rho_\sigma^2\|\sigma\|=c(\sigma)^{-2}$, the constraint
$\|w\|^2\leq\|\sigma\|\gamma^{-2}$ is equivalent to the constraint
$\|w_o\|^2\leq c(\sigma)^{-2}\gamma^{-2}$ in \cite{NGH:2024}.
Thus, for the same control law, both parametrizations describe the
same admissible disturbances in the guaranteed-cost problem.
However, the formulation considered here places the disturbance term entirely in the
part of $\dot V$ weighted by $1/\sqrt{\|\sigma\|}$, which has an important impact on reducing conservatism, as will be discussed afterwards.  

The following results are derived using the same Lyapunov function candidate adopted in \cite{NGH:2024}, similar to the one proposed in \cite{MO:2008},
\begin{equation*}
     V(x) = x^T R(\sigma) P R(\sigma) x
\end{equation*}
where $P \in \mathbb{R}^{2n \times 2n}$ is a symmetric positive definite matrix. Defining $V(0) = 0$, the function $V(x)$ is everywhere continuous and differentiable except on the set $\mathbb{S} = \{ x \in \Rf^{2n}  | \sigma = 0 \}$. In addition, there exist positive scalars $\epsilon$ and $\theta$ such that $\epsilon \|R(\sigma)x\|^2 \leq V(x) \leq \theta \|R(\sigma)x\|^2$, and due to the fact that $\|R(\sigma)x\|^2 \geq  \alpha^2 \|\sigma \|^2  \!+\! \|z \|^2$, then $V(x)$ is radially unbounded. 

The time derivative of the Lyapunov function candidate is given by
	\begin{align} 
    \label{eq:simple_Vdot}
		\dot  V(x) & = 2 x^T  R(\sigma)  P R(\sigma) \dot x  + 2 x^T  R(\sigma)  P \dot{R} (\sigma) x
	\end{align}
From \eqref{eq:dot_x}, it follows that 
\begin{align}  
\label{eq:Rxdot}
		 R(\sigma) \dot x  & =  c(\sigma) \Big( G_0^T H_L G_0  x + A_K R(\sigma) x \Big) \!+\! \bigg( \frac{1}{\sqrt{\| \sigma \| }} \bigg)   F_0  w  
\end{align}
since $R(\sigma) L(\sigma) \!=\! c(\sigma)I_{2n}$ and $R(\sigma) G_0^T \!=\! c(\sigma) G_0^T$. Moreover, as shown in \cite{GNH:2024,NGH:2024},
\begin{equation}
		\label{eq:Rdotx}
\begin{aligned}
		\dot{R}(\sigma) x = & - \left ( \frac{1}{\sqrt{\|\sigma\|}} \right ) E_0 \Pi_\sigma \left( H_L G_0 x + B K R(\sigma) x \right )              \end{aligned}
\end{equation}
where $E_0 = [(1/2)I_n~0]^T \in \Rf^{2n \times n}$ and the rank one symmetric matrix
\begin{align} \label{eq:Pi_sigma}
		\Pi_\sigma = \frac{\sigma \sigma^T}{ \|\sigma\|^2 }
\end{align}
is a projection matrix that satisfy, $\Pi_\sigma = \Pi_\sigma^T$,  $\Pi_\sigma^2  = \Pi_\sigma$ and $\|\Pi_\sigma\| = 1 $ for every $\sigma\ne0$.
Substituting \eqref{eq:Rxdot} and \eqref{eq:Rdotx} into \eqref{eq:simple_Vdot} the time derivative of $V(x)$ can be expressed as
\begin{align} 
\label{eq:Vdot}
		 \dot  V(x) & = \left( \frac{2}{\sqrt{\|\sigma\|}} \right ) x^TR(\sigma) P \Big(  F_0 w -  E_0 \Pi_\sigma BK R(\sigma) x \Big)
         \nonumber \\ & + 2 c(\sigma) x^T R(\sigma)P \bigg( A_K + c(\sigma)^{-1} G_0^T H_L G_0      \nonumber \\
& ~~~~~~~~~~~~~~~~~~~~~~ - g_\sigma G_0^T \Pi_\sigma H_L G_0 \bigg) R(\sigma) x     
	\end{align}
where $g_\sigma  = 1 / \big ( 2 c(\sigma)^2\sqrt{\|\sigma\|} \big ) \in [0, 1/(8\alpha)]$, and we have used the fact that $G_0 x = c(\sigma)^{-1} G_0 R(\sigma) x$. 

Before proceeding, we split the scalar function $c(\sigma)$ into its linear and nonlinear components ($\alpha$) and ($1/\sqrt{\| \sigma \|}$), leading to two separate matrix inequalities. These inequalities are then combined to express the Lyapunov function derivative in terms of the controlled output. Thus, the time derivative of $V(x)$ can be rewritten as 
\begin{align} 
\label{eq:Vdot_split}
		 \dot  V(x) & = 2 \alpha x^T R(\sigma)P \bigg( A_K + \alpha^{-1} G_0^T H_L G_0   \nonumber \\ &   ~~~~~~~~~~~~~~~~~~~~~~- g_\sigma G_0^T \Pi_\sigma H_L G_0   
 \bigg) R(\sigma) x \nonumber \\ & +  \left ( \frac{2}{\sqrt{\|\sigma\|}} \right ) x^TR(\sigma)P \bigg(  \big( A_K \!-\! E_0 \Pi_\sigma BK \big)  R(\sigma) x  \nonumber \\ &  ~~~~~~~~~~~~~ + F_0 w  - g_\sigma G_0^T \Pi_\sigma H_L G_0  R(\sigma) x \bigg) 
	\end{align}

We now derive upper bounds for the relevant terms in the Lyapunov function derivative. 
First, for comparison with \cite{GNH:2024}, consider the disturbance-free case ($w=0$) with $H_L=0$ and $\alpha=0$. Thus, the nonlinear contribution to \eqref{eq:Vdot_split} reduces to
\begin{equation}
\label{eq:Vn}
\dot V_{n}= \frac{2}{\sqrt{\|\sigma\|}}\, x^TR(\sigma) P \big(A_K-E_0 \Pi_\sigma BK\big) R(\sigma) x
\end{equation} 
The term $ A_K - E_0 \Pi_\sigma B K $ was treated in previous works exploiting the useful properties of the projection matrix $\Pi_\sigma$ and can be expressed as
\[ A_0 + G_0^T \Bigg( I_n - \frac{1}{2} \Pi_\sigma \Bigg) BK \]
noting that $E_0 = G_0^T/2$. To obtain a tighter bound, we recenter the projection-dependent matrix uncertainty at the midpoint of its spectral interval. Since the eigenvalues of  $I_n-\Pi_\sigma/2$ belong to $[1/2,1]$, this recentering reduces the radius of the norm-bounded uncertainty from  $1/2$ to $1/4$ . The resulting normalized uncertainty leads to the Householder matrix
\begin{equation}
\label{eq:Delta_sigma}
  \Delta_\sigma = I_n - 2 \Pi_\sigma 
\end{equation}
which has the following important properties  $\Delta_\sigma^T = \Delta_\sigma$ and $\Delta_\sigma^2  = I_n$ for every $\sigma\ne0$. Accordingly, since $G_0^T B = B_0$, the term  $ A_K - E_0 \Pi_\sigma B K $ can be rewritten as

\begin{align}
    \label{eq:DeltaBK}
 A_0 + B_0 K - E_0 \Pi_\sigma B K & = A_0 + \frac{3}{4} B_0 K +  \overline{E}_0 \Delta_\sigma B K  \nonumber \\ & = \overline{A}_K  +  \overline{E}_0 \Delta_\sigma B K      
\end{align}
where $ \overline{A}_K \!=\! A_0 \!+\! (3/4) B_0 K$ and $\overline{E}_0 \!=\! [(1/4)I_n~0]^T \! \in \! \Rf^{2n \times n}$. For $\mu \!>\!  0 $, the factorization
\begin{align} \label{eq:usual_fac}
 \frac{1}{\mu}  \Big (BK +  \mu \Delta_{\sigma} \overline{E}_0^T P \Big )^T \Big (  BK +  \mu \Delta_{\sigma} \overline{E}_0^T P \Big ) \geq 0
\end{align}
yields
\begin{align} \label{eq:mu_bound}
	 (BK)^T & \Delta_\sigma \overline{E}_0^T P  + P \overline{E}_0 \Delta_\sigma B K \nonumber \\ & \leq  \mu P \overline{E}_0 \Delta_\sigma^2 \overline{E}_0^T P + \mu^{-1} (BK)^T B K \nonumber \\
	& = \mu P \overline{E}_0 \overline{E}_0^T P + \mu^{-1}(BK)^T B K
\end{align}

Taking into account that the previous bound associated with \eqref{eq:Vn} in \cite{GNH:2024} requires the following matrix inequality to hold
\begin{align}
    \label{eq:MI_TAC}
    W_T & = A_0^T P + K^T B_0^T P + P A_0 + P B_0 K \nonumber \\ & ~~~+ \bar \mu P E_0 E_0^T P + \bar{\mu}^{-1} (BK)^T B K < 0
\end{align}
where $\bar\mu>0$ and defining $\bar \mu = \mu/2$, the inequality \eqref{eq:mu_bound} can be rewritten as 
\begin{align} \label{eq:mu_bar_bound}
	\frac{1}{2} (BK)^T & \Delta_\sigma E_0^T P  + \frac{1}{2} P E_0 \Delta_\sigma B K \nonumber \\ 
	& \leq \frac{1}{2} \bar \mu P E_0 E_0^T P + \frac{1}{2 \bar \mu }(BK)^T B K
\end{align}
leading to the following matrix inequality obtained through the Householder-based reformulation 
\begin{align}
    \label{eq:MI_new}
    W_n & = A_0^T P + \frac{3}{4}K^T B_0^T P + P A_0 + \frac{3}{4} P B_0 K \nonumber \\ & + \frac{1}{2}\bar \mu P E_0 E_0^T P + \frac{1}{2}\bar{\mu}^{-1} (BK)^T B K < 0
\end{align}
Subtracting \eqref{eq:MI_new} from \eqref{eq:MI_TAC} yields
\begin{align}
    \label{eq:MI_diff}
    W_T - W_n & = \frac{1}{4}K^T B_0^T P + \frac{1}{4} P B_0 K \nonumber \\ & + \frac{1}{2}\bar \mu P E_0 E_0^T P + \frac{1}{2 \bar{\mu}} (BK)^T B K \nonumber \\ & = \frac{1}{2 \bar \mu}\Big( BK + \bar \mu E_0^TP \Big)^T \Big( BK + \bar \mu E_0^TP \Big) \geq 0     
\end{align}
which implies that $W_n \leq W_T$ for the same $P$, $K$, and $\bar\mu$.

We now return to the case with linear dynamics ($\alpha>0$) and with admissible disturbances. Simple algebraic manipulations establish that
\begin{align*}
%\label{eq28} 
w^Tw  & \leq  \| \sigma \| \gamma^{-2}    \nonumber \\
& =  \gamma^{-2} \rho_\sigma^2 x^T R(\sigma)G_0^TG_0R(\sigma)x \nonumber \\
& \leq \gamma^{-2} x^T R(\sigma)G_0^TG_0R(\sigma)x
\end{align*}
where $\rho_\sigma  = 1 / \big ( c(\sigma)\sqrt{\|\sigma\|} \big ) \in (0, 1]$. Thus, the following upper bound can be obtained
\begin{align}
\label{eq:beta_bound} 2x^TR(\sigma)PF_0w & \leq x^TR(\sigma)\Big ( \beta PF_0F_0^TP \nonumber \\
& ~~~~~~ + \beta^{-1} \gamma^{-2} G_0^TG_0 \Big ) R(\sigma) x
\end{align}
Similarly, for $\pi > 0$, the factorization
\begin{align*} 
%\label{eq:usual_fac_pi}
 \frac{1}{\pi}  \Big (  g_\sigma H_L G_0 +  \pi \Pi_{\sigma} G_0 P  \Big )^T \Big (   g_\sigma H_L G_0 +  \pi \Pi_{\sigma} G_0 P\Big ) \geq 0
\end{align*}
leads to
\begin{align} \label{eq:pi_bound}
	- g_\sigma G_0^T H_L^T  & \Pi_\sigma G_0 P    - g_\sigma P G_0^T \Pi_\sigma H_L G_0 \nonumber \\ & \leq  \pi P G_0^T \Pi_\sigma^2 G_0 P + \pi^{-1}  g_\sigma^2 G_0^T  H_L^T H_L G_0  \nonumber \\
	& \leq \pi P G_0^T  G_0 P + \pi^{-1} \alpha^{-2} \overline{G}_0^T H_L^T H_L \overline{G}_0 \end{align}
where $\overline{G}_0 = [(1/8)I_n~0]$.

In \cite{NGH:2024}, the linear dynamics are bounded
through quadratic terms involving $H_L^T H_L$,
which do not explicitly exploit potentially
stabilizing contributions of $H_L$.  We now refine
this analysis by retaining part of the linear
dynamics explicitly while tightening the bound
on the projection-dependent terms. Note that
\begin{align*}
\alpha^{-1} G_0^T H_L G_0 & - g_\sigma G_0^T \Pi_\sigma H_L G_0 = \\ & \alpha^{-1} G_0^T \big( I_n - \alpha g_\sigma \Pi_\sigma \big) H_L G_0 
\end{align*}
The same spectral-centering principle can be applied to the linear contribution. Since the eigenvalues of $I_n-\alpha g_\sigma\Pi_\sigma$ lie in $[7/8,1]$, recentering at the midpoint $15/16$ reduces the radius of the norm-bounded uncertainty from $1/8$ to $1/16$, yielding the following Householder-based reformulation
\begin{equation}
\label{eq:linear_decompostion}
I_n \!-\! \alpha g_\sigma \Pi_\sigma
 \!=\! \frac{15}{16}I_n \!+\! \frac{1}{16}\Omega_\sigma,  
\end{equation}
where $\Omega_\sigma^T = \Omega_\sigma   \in \mathbb{R}^{n \times n}$  is
a convex combination of the identity matrix and
the Householder matrix $\Delta_\sigma$, given by
\begin{equation}
\label{eq:Omega}
\Omega_\sigma = (1 - \lambda_\sigma) I_n +
\lambda_\sigma\Delta_\sigma.
\end{equation}
with $ \lambda_\sigma = 8 \alpha g_\sigma \in [0,1], $
Exploiting the symmetry and orthogonality
of the Householder matrix $\Delta_\sigma$,
we obtain
\begin{align*}
\Omega_\sigma^T \Omega_\sigma & = (1-\lambda_\sigma)^2 I_n + 2 \lambda_\sigma ( 1 - \lambda_\sigma) \Delta_\sigma  + \lambda_\sigma^2 I_n\\
& = I_n - \lambda_\sigma (1 -\lambda_\sigma ) \Big (I_n - \Delta_\sigma \Big)^T \Big(I_n - \Delta_\sigma \Big) 
\end{align*}
Hence
\begin{align}
\nonumber
I_n - \Omega_\sigma^T \Omega_\sigma
& = \lambda_\sigma (1-\lambda_\sigma) \Big( I_n-\Delta_\sigma \Big)^T
\Big( I_n-\Delta_\sigma \Big) 
\geq 0.    
\end{align}
which establishes the important norm-bounded property 
\begin{equation}
    \label{eq:Omega_bound}
    \Omega_\sigma^T \Omega_\sigma \leq I_n
\end{equation}

For $\bar \pi > 0$, the factorization
\begin{align*} 
%\label{eq:usual_frac_pi}
 \frac{1}{\bar \pi}  \Big ( \frac{1}{16 \alpha} H_L G_0 \!-\!  \bar \pi \Omega_{\sigma} G_0 P  \Big )^T \Big (   \frac{1}{16 \alpha} H_L G_0  \!-\!  \bar \pi \Omega_{\sigma} G_0 P\Big ) \! \geq \! 0
\end{align*}
leads to
\begin{align} \label{eq:bar_pi_bound}
	 \alpha^{-1} & \frac{1}{16} G_0^T  H_L^T   \Omega_\sigma G_0 P    + \alpha^{-1} \frac{1}{16} P G_0^T \Omega_\sigma H_L G_0 \nonumber \\[1mm] & \leq  \bar \pi P G_0^T \Omega_\sigma^2 G_0 P + \bar{\pi}^{-1} \alpha^{-2} \frac{1}{256} G_0^T  H_L^T H_L G_0  \nonumber \\[1mm]
	& \leq \bar \pi P G_0^T  G_0 P + \bar{\pi}^{-1} \alpha^{-2} \widetilde{G}_0^T H_L^T H_L \widetilde{G}_0 \end{align}
where $\widetilde{G}_0 = [(1/16)I_n~0]$.

Thus, the projection-dependent contribution
is bounded through $H_L^TH_L$, whereas the remaining linear term is retained explicitly, allowing the computed gains to reflect the actual linear dynamics. Indeed, the term $\alpha^{-1} (15/16) G_0^T H_L G_0$ can be incorporated in $A_0$, resulting in the modified matrices
\begin{align}
    \label{eq:AH}
    A_H \!=\! \left [ \begin{array}{cc} \alpha^{-1} \frac{15}{16} H_L & 0 \\[2mm] I_n & 0 \end{array} \right ]
\end{align}
and
\begin{align}
    \label{eq:AK_alpha}
    A_{K \alpha} \!=\! \left [ \begin{array}{cc} \alpha^{-1} \frac{15}{16} H_L + BK_1 & B K_2 \\[2mm] I_n & 0 \end{array} \right ]
\end{align}
Thus, the time derivative of the Lyapunov function (\ref{eq:Vdot_split}) can be upper bounded by 

\begin{align}
\label{eq32} \dot  V(x) & \leq  \alpha x^T R(\sigma) \bigg ( A_{K \alpha}^T P + P A_{K \alpha} + \bar{\pi} PG_0^TG_0P  \nonumber \\ & ~~~~~~~~~~~~~~~~~+  \bar{\pi}^{-1} \alpha^{-2} \widetilde{G}_0^T H_L^T H_L \widetilde{G}_0  \bigg) R(\sigma) x  \nonumber \\  &
+  \bigg( \frac{1}{\sqrt{\| \sigma \| }} \bigg) x^T R(\sigma) \bigg( \bar{A}_K^T P \!+\! P \bar{A}_K \!+\! \mu P \overline{E}_0 \overline{E}_0^TP \nonumber \\  &  + \mu^{-1}K^TB^TBK + \beta PF_0F_0^TP + \beta^{-1} \gamma^{-2} G_0^TG_0 \nonumber \\
& ~~ + \pi PG_0^TG_0P  +  \pi^{-1} \alpha^{-2} \overline{G}_0^T H_L^T H_L \overline{G}_0  \bigg ) R(\sigma) x
\end{align}

Consider the controlled output $\xi = C_K R(\sigma) x$ and impose the two matrix inequalities
\begin{align}
		\label{eq:MI_L}  &  A_{K\alpha}^T  P + P A_{K\alpha}   + \bar{\pi} P G_0^T G_0 P \nonumber \\ & ~~~~~~~~+  \bar{\pi}^{-1} \alpha^{-2} \widetilde{G}_0^T H_L^T H_L \widetilde{G}_0  \!+\! C_K^T C_K \!<\! 0
\end{align}
and
\begin{equation}
	\begin{aligned}
        \label{eq:MI_NL}  &  \overline{A}_K^T P + P \overline{A}_K + P \left [ \begin{array}{c} \overline{E}_0^T \\[1mm] F_0^T \\[1mm] G_0 \end{array} \right ]^T Z_d \left [ \begin{array}{c}  \overline{E}_0^T \\[1mm] F_0^T \\[1mm] G_0 \end{array} \right ] P + \\[2mm] & + \left [ \! \!\begin{array}{c} B K \\[1mm] \gamma^{-1}  G_0 \\[1mm]  \alpha^{-1} H_L \overline{G}_0 \end{array} \!\! \right ]^T \! \! Z_d^{-1} \! \left [ \! \! \begin{array}{c} BK \\[1mm] \gamma^{-1}  G_0 \\[1mm]  \alpha^{-1} H_L \overline{G}_0 \end{array} \! \! \right ]  + C_K^T C_K \!<\! 0
	\end{aligned}
\end{equation}
where $Z_d = {\rm diag}(\mu I_n, \beta I_n, \pi I_n)$.

Both inequalities are strict. Hence, the previously introduced positive scalar $\epsilon$ can be chosen sufficiently small such that
each left-hand side is bounded above by $-\epsilon I_{2n}$.
By \eqref{eq32}, for $\sigma\ne0$,
\begin{align}
\label{eq:Vdot_xi}
  \dot V(x) \leq -\xi^T W(\sigma)\xi
                 -\epsilon c(\sigma)\|R(\sigma)x\|^2,
  \quad W(\sigma)=c(\sigma)I_q.
\end{align}
Since $c(\sigma) \! \geq \! 1/\sqrt{\|\sigma\|}$, $\|R(\sigma)x\| \!=\! \sqrt{c(\sigma)^2\|\sigma\|^2 \!+\! \|z\|^2} \! \geq \! \sqrt{\|\sigma\|}$, there exist $\theta>0$, satisfying $0<P<\theta I_{2n}$, such that 
\begin{align}
\label{eq:Vdot_finite_time}
  \dot V(x) \leq -\frac{\epsilon}{\sqrt{\theta}}\sqrt{V(x)} .
\end{align}
On $\mathbb S \! \setminus \! \{0\}$, the first state equation gives
$\dot\sigma \!=\! BK_2z \! \ne \! 0$. The crossing argument in
\cite{GNH:2024,NGH:2024} therefore applies, and
\eqref{eq:Vdot_finite_time} establishes global finite-time stability
of the origin.

Moreover, since $\|\xi\|\leq\|C_K\|\|R(\sigma)x\|$,
\eqref{eq:Vdot_xi} gives
\[
  \bigl(\|C_K\|^2+\varepsilon\bigr)\xi^T W(\sigma)\xi
  \leq -\|C_K\|^2\dot V(x).
\]
Note that the same $\varepsilon \! > \!0$ applies to every admissible disturbance. Integrating the preceding inequality yields, for every initial condition $ x(0)  \!=\! x_0 \! \ne \! 0$,
\begin{equation}
\label{eq:perf_index}
  \sup_{\|w\|^2\leq\|\sigma\|\gamma^{-2}}
  \int_0^\infty \xi^T W(\sigma)\xi\,dt < V(x_0).
\end{equation}
The above results are summarized in the following theorem.
\begin{theorem} \label{theo01}
Consider the closed-loop system \eqref{eq:dot_x}, suppose that assumptions (A1)--(A3) hold, and let $\gamma >0 $ be given. If there exist a design parameter $\alpha>0$, a positive scalar $\bar{\pi}$, a symmetric matrix $0 < P $, control gains $K$ and $K_L$, and positive scalars $\mu$, $\beta$, $\pi$, with $ Z_d =  \operatorname{diag} \big(\mu I_n,~\beta I_n,~\pi I_n \big)$ such that matrix inequalities \eqref{eq:MI_L} and \eqref{eq:MI_NL} are satisfied, then the closed-loop system \eqref{eq:dot_x} is globally finite-time stable. Moreover, for every nonzero initial condition $x(0) = x_0 $, the guaranteed-cost bound \eqref{eq:perf_index} holds for all admissible disturbances. %\hfill \QED
\end{theorem} 

The proposed formulation introduces an additional linear state feedback term and modifies the matrix inequalities used for gain design. To assess how these modifications affect conservatism, the next section compares the proposed and earlier inequalities for the same control law. In particular, we examine whether feasibility of the conditions in \cite{NGH:2024} implies feasibility of the corresponding conditions derived here.

\section{Analytical Demonstration of Reduced Conservatism}

The additional linear feedback term $K_L \sigma $  was not included in the earlier MSTA formulations. For comparison purposes, we therefore set $K_L = 0$, yielding $H_L = H$.

The formulation proposed in \cite{NGH:2024} extends the results of \cite{GNH:2024}, incorporating linear dynamics 
and employing the single matrix inequality 
\begin{align}
W_o= & A_K^T P + PA_K +\mu_o P E_0 E_0^{T}P
      +\mu_o^{-1}(BK)^{T}(BK) \notag\\
 & +\beta PF_0F_0^{T} P +\beta^{-1}\gamma^{-2}G_0^{T}G_0
 +\pi_o PG_0^{T}G_0 P  \notag\\     & ~~~ +\pi_o^{-1}\alpha^{-2}G_0^{T}H^{T}HG_0
      +C_K^{T}C_K < 0,
\label{eq:Wo}
\end{align}
with $\mu_o,\beta,\pi_o,\gamma>0$. The new analysis separates the linear and nonlinear contributions to $\dot V(x)$, which are required to satisfy two distinct matrix inequalities. 

\begin{align}
\label{eq:W_ell}
W_\ell \!=\! & A_K^TP \!+\! P A_K \!+\! \alpha^{-1} \frac{15}{16} \Bigg(  PG_0^{T} H G_0 \!+\! G_0^T H^T G_0 P  \Bigg) \notag \\
 & + \bar{\pi} P G_0^T G_0 P + \alpha^{-2} \bar{\pi}^{-1} \widetilde{G}_0^T H^T H \widetilde{G}_0
 +C_K^T C_K < 0.
\end{align}
and
\begin{align}
\label{eq:Wnl}
W_{\mathrm{nl}} & = \bar{A}^T_K P +  P\bar{A}_K
 +\mu_n P \overline{E}_0 \overline{E}_0^T P
 +\mu_n^{-1}(BK)^T(BK) \notag \\
 &~~~~~~+\beta PF_0F_0^T P
 +\beta^{-1}\gamma^{-2} G_0^TG_0
 +\pi_n P G_0^T G_0P \notag \\ &
 ~~~~~~~~~~~~+\pi_n^{-1}\alpha^{-2} \overline{G}_0^T H^T H \overline{G}_0  +C_K^TC_K < 0.
\end{align}

In the previous formulation, the single matrix inequality was multiplied by the scalar function $c(\sigma)=\alpha+1/\sqrt{\|\sigma\|}$. Thus, the corresponding upper bound on the Lyapunov derivative can equivalently be separated into two contributions, both characterized by the same matrix $W_o$.

The following theorem analytically establishes that the proposed LMI conditions are less conservative than the corresponding MSTA stability conditions employed in previous works.

\begin{theorem}\label{theo02}
Let $K_L=0$, and fix $\alpha>0$,
$\gamma>0$, $P>0$, $K$, and the weights $C,D$. For the same plant matrices in
\eqref{eq:Wo}--\eqref{eq:Wnl} and any $\mu_o,\beta,\pi_o>0$, use
the same $\beta$ in $W_o$ and $W_{\mathrm{nl}}$, and set
\begin{equation}
\label{eq:mapping}
  \bar\pi=\frac{\pi_o}{16},\qquad \mu_n=2\mu_o,\qquad \pi_n=\pi_o .
\end{equation}
Then
\begin{equation}
\label{eq:dominance}
 W_\ell < W_o,\qquad W_{\mathrm{nl}} \leq W_o .
\end{equation}

Consequently, $W_o \!<\! 0$ implies that both $W_\ell \!<\! 0$ and
$W_{\mathrm{nl}} \!<\! 0$.
\end{theorem}
\proof
    For the nonlinear part, setting $\mu_n = 2 \mu_o$ and $\pi_n = \pi_o$ and using \eqref{eq:MI_diff}, it follows that
\begin{align}
\label{eq:Wo_Wnl_diff}
W_o - W_{\mathrm{nl}} & =  \frac{1}{2 \mu_o}\Big( BK + \mu_o E_0^TP \Big)^T \Big( BK + \mu_o E_0^TP \Big) \notag \\ & ~~~~~~~~~~~~~~~~+ \alpha^{-2} \pi_o^{-1} \frac{63}{64} G_0^T H^T H G_0 \geq 0 
\end{align}
Thus, it is possible to conclude that $  W_{\mathrm{nl}} \leq W_o$.

For the linear part, setting $\bar \pi = \pi_o/16$, one has that
\begin{align}
\label{eq:W_ell_aux}
W_\ell & \!=\!  A_K^TP \!+\! P A_K \!+\! \alpha^{-1} \frac{15}{16} \Bigg(  PG_0^{T} H G_0 \!+\! G_0^T H^T G_0 P  \Bigg) \notag \\
 & \!+\! \frac{1}{16} \pi_o  P G_0^T G_0 P \!+\! \alpha^{-2} \frac{1}{16} {\pi_o}^{-1} G_0^T H^T H G_0
 \!+\! C_K^T C_K.
\end{align} 
Subtracting \eqref{eq:W_ell_aux} from \eqref{eq:Wo}, we get
\begin{align}
\label{eq:Wo_Wl_diff}
W_o - W_\ell & = \frac{15}{16} \Bigg[ \pi_o P G_0^T G_0 P - \alpha^{-1} \Big( P G_0^T H G_0 \notag \\ & + G_0^T H^T G_0 P \Big) + \alpha^{-2} \pi_o^{-1} G_0^T H^T H G_0 \Bigg] + Q_0 
\end{align}
where 
\begin{align}
    \label{eq:Q}
    Q_0 & = \mu_o P E_0 E_0^{T}P
      +\mu_o^{-1}(BK)^{T}(BK) \notag\\
 & +\beta PF_0F_0^{T} P +\beta^{-1}\gamma^{-2}G_0^{T}G_0 
 \end{align}
Note that each term is positive semidefinite. Moreover, the last two quadratic forms cannot vanish simultaneously at a nonzero vector. Indeed, if $G_0v=0$, then $v=F_0v_2$, and $F_0^TPv=0$ implies $v_2=0$ because $F_0^TPF_0 > 0$. Hence $Q_0 > 0$.
The two terms involving $\beta$ arise from the disturbance bound. In the proposed formulation, they enter only $W_{\mathrm{nl}}$, so their sum contributes directly to the strict gap between $W_o$ and $W_\ell$.

Noting that the terms in brackets in \eqref{eq:Wo_Wl_diff} form a perfect square
\begin{align*}
\label{eq:perfect_square}
\frac{1}{\pi_o} \Bigg( \pi_o G_0 P - \alpha^{-1} H G_0\Bigg)^T  \Bigg( \pi_o G_0 P - \alpha^{-1} H G_0\Bigg) \geq 0
\end{align*}
It is possible to conclude that $ W_\ell < W_o $.
By \eqref{eq:dominance}, $W_o<0$ implies both $W_\ell<0$ and
$W_{\mathrm{nl}}<0$, which completes the proof.
\endproof

It is worth noting that the stability conditions for the nonlinear subsystem given in \cite{GNH:2026} reduce to those in \cite{NGH:2024} when the coupling with the internal dynamics is removed, except for some extra terms introduced by the interconnected-system analysis. As a result, the analytical dominance from Theorem~\ref{theo02} also holds for the related MSTA stability bounds in that framework.

In the next section, the conditions of Theorem \ref{theo01} are reformulated as LMIs in all decision variables except \(\alpha>0\), while accounting for all admissible convex uncertainties.

\section{LMI-Based control design}

The upper bound $V(x_0)$ on the performance index \eqref{eq:perf_index} depends on the decision variable $\alpha$ and the initial condition. For completeness, we briefly recall the guaranteed-cost formulation adopted in \cite{NGH:2024}. From \eqref{eq:z}, the initial condition is
\begin{equation}
	\label{eq:x0}
x_0 = \left [ \begin{array}{c} \sigma_0 \\ \eta_0 + (BK_2)^{-1} f_0 \end{array} \right ] 
\end{equation}
where $f_0 \!=\! f(0)$. Assuming $ 
\|f_0\| \! \leq \!  \delta_0
\!= \! \|(BK_2)^{-1}\|^{-1}\kappa$, for some $\kappa >0$
the transformed initial condition can be represented as
\begin{equation*}
%	\label{eq36}
R(\sigma_0) x_0 = q_0 + F_0 \Delta z,~\forall \|\Delta z\| \leq \kappa 
\end{equation*}
where $q_0=[c(\sigma_0) \sigma_0^T~\eta_0^T]^T$. Hence, the effect of the unknown initial disturbance can be accounted for by seeking the smallest $\theta$ such that $V(x_0)\leq\theta$ for all $\|\Delta z\|\leq\kappa$. This can be accomplished  by the S-procedure (see \cite{NGH:2024} for more details), which requires the existence of $\zeta>0$ such that $ \zeta I_n > F_0^T P F_0. $ and 
\begin{equation}
	\label{eq:Sprocedure}
 \theta - \zeta \kappa^2  \geq q_0^T \Big ( P^{-1} - \zeta^{-1}F_0F_0^T \Big)^{-1} q_0
\end{equation}

The conditions of Theorem~\ref{theo01} and \eqref{eq:Sprocedure} can be cast as LMIs through the one-to-one change of variables $  (P^{-1}, K P^{-1}) \Leftrightarrow (X, Y) $, 
while $Z_d$ remains unchanged. Convex uncertainties are readily incorporated due to the linear dependence on $B$ and $H$. For a given initial condition $x_0 \neq 0$ and fixed $\alpha$, the resulting convex optimization problem minimizes the guaranteed-cost bound over the remaining decision variables. The corresponding robust design is stated in the following corollary.
\begin{corollary}   \label{coro01}
Suppose that Assumptions~(A1)--(A3) hold and consider the LMIs are feasible
\begin{align}
    \label{eq:LMI_linear} 
    \left[ \begin{array}{ccc} \left ( \begin{array}{c}  A_{Hi} X + B_{0i}Y  + \\ +X A_{Hi}^T + Y^T B_{0i}^T + \\  + \bar{\pi} G_0^T G_0 \end{array} \right )  & \bullet  & \bullet  \\ \alpha^{-1} H_{Li} \widetilde{G}_0X   & -\bar{\pi} I_n & \bullet \\ C X +  DY & 0 & -I_q \end{array} \!\! \right] <0
\end{align}
\begin{align}
	\label{eq:LMI_nao_linear}  \left [ \begin{array} {ccc} \left ( \begin{array}{c} A_0X+ (3/4)B_{0i}Y + \\ + XA_0^T + (3/4) Y^T B_{0i}^T + \\ + \left [ \begin{array}{c} \overline{E}_0^T \\ F_0^T \\ G_0 \end{array} \right ]^T Z_d \left [ \begin{array}{c} \overline{E}_0^T \\ F_0^T \\ G_0 \end{array} \right ] \end{array} \right ) & \bullet & \bullet \\ \left (  \begin{array}{c} B_iY \\ \gamma^{-1}G_0 X \\ \alpha^{-1} H_{Li} \overline{G}_0 X \end{array} \right ) & -Z_d & \bullet \\ CX+DY & 0 & - I_q \end{array} \right ] < 0
\end{align}
for $i \in \Kn$ and 
\begin{align}
	\label{eq:LMI_S_procedure}  \left [ \begin{array} {ccc} \theta - \zeta \kappa^2 & \bullet & \bullet \\ \left ( \begin{array}{c} \left ( \frac{\sigma_0}{\sqrt{\|\sigma_0\|}} + \alpha \sigma_0 \right )  \\ \eta_0 \end{array} \right ) & X & \bullet \\ 0 & F_0^T & \zeta I_n \end{array} \right ] > 0
\end{align}
and the outer unidimensional and the inner convex programming  problem 
\begin{align}
	\label{eq:optimization_problem} \inf_{\alpha>0} \ \inf_{X, Y, Z_d, \theta, \zeta} \{ \theta : (\ref{eq:LMI_linear})-(\ref{eq:LMI_S_procedure}) \} 
\end{align}
The closed-loop system (\ref{eq:dot_x}) governed by the state feedback robust MSTA control gain $K = YX^{-1}$ and the linear control gain $K_L$ is globally finite-time stable, and the performance index satisfies 
\begin{align} \label{eq43}
		\int_0^\infty \xi^T W(\sigma) \xi dt < \theta
\end{align}
for all disturbance such that $\| \dot f(t) \| \leq \delta, \forall t \geq 0$,  $\|f(0) \| \leq \delta_0$ for a given initial state $0 \neq \sigma_0 = \sigma(0) \in \Rf^{n}$. 
\end{corollary}

The optimization in \eqref{eq:optimization_problem} is performed in two stages. For each fixed $\alpha>0$, the resulting problem is convex in the remaining decision variables, while $\alpha$ is selected through a one-dimensional line search. 
Whenever \eqref{eq:optimization_problem} is feasible, this procedure yields the minimum guaranteed-cost bound. Additionally, under polytopic uncertainty, the disturbance bounds are given by
\begin{align} 
\label{eq:delta}  \delta & = \inf_{B \in \mathbb{B}} \|(BK_2)^{-1} \|^{-1} \gamma^{-1} \\
\label{eq:delta0}  \delta_0& = \inf_{B \in \mathbb{B}} \|(BK_2)^{-1} \|^{-1} \kappa 
\end{align} 
which can be determined using the procedure proposed in \cite{GHN:2024}. Finally, the guaranteed-cost bound $\theta$  obtained from \eqref{eq:optimization_problem} is not restricted to the particular initial condition used in the optimization. Indeed, applying the Schur complement to \eqref{eq:LMI_S_procedure} gives
\begin{align} 
\label{eq:ellipsoid}  q_0^T \Big ( X - \zeta^{-1}F_0F_0^T \Big )^{-1} q_0 < \theta - \zeta \kappa^2
\end{align} 
Therefore, the same bound $\theta$  holds for every $q_0$  belonging to the ellipsoid defined by \eqref{eq:ellipsoid}. The theoretical results are illustrated through the examples presented in the next section.

\section{Illustrative Examples}

\subsection{Academic Example}

We first consider the academic example proposed in \cite{NGH:2024} to assess the improvements achieved with the new formulation. The control design problem was solved using MATLAB routines, while the numerical simulations were performed using the first-order Euler method with a fixed step size of $10^{-5}$.
The system is of the form \eqref{eq:main_system}, with $n=4$ and matrices 
\begin{align*} 
H & = \left [ \begin{array}{rrrr} 1 & 1 & 1 & 1 \\ -1 & 1 & 1 & 1 \\ -1 & -1 & 1 & 1 \\ -1 & -1 & -1 & h \end{array} \right ], \ \ \
B & = \left [ \begin{array}{rrrr} 1 & 1 & 0 & 0 \\ 1 & 2 & 0 & 0 \\ 0 & 0 & 1 & 0 \\ 0 & 0 & b & 2 \end{array} \right ]
\end{align*}
where $(h, b)$ are uncertain parameters belonging to the box $|h| \leq 1$ and $|b| \leq 1$ with $N=4$ vertices. Note that all matrices $H_i, i \in \Kn$ are unstable. Finally, we have considered the external disturbance given by  
\begin{equation}
\label{eq:f_VSS}
 f(t) = (1/10){\rm cos}(3 t) \left[ \begin{array}{cccc} 1 & 1 & 1 & 1 \end{array} \right]^T 
\end{equation}
which admits the bounds $\|\dot f(t)\| \! \leq \! 0.6$ for all $t \! \geq \! 0$ and $\|f(0)\| \!=\! 0.2$. We have chosen the design parameters $\kappa \!=\! 0.50$, $\gamma \!=\! 1.25$, and the matrices $C = [I_8~0]^T \in \Rf^{12 \times 8}$ and $D = [0~2I_4]^T \in \Rf^{12 \times 4}$. All time simulations have been performed by solving the closed-loop system equations (\ref{eq:dot_sigma})-(\ref{eq:dot_eta}) with initial conditions $\sigma(0)=[1~1~1~1]^T$ and $\eta(0) = [0~0~0~0]^T$. In \cite{NGH:2024}, for $\alpha =0.75$, the optimal gains 
\begin{align*}
K_1 & = \left [ \begin{array}{rrrr}  
 -127.6435  &  67.6287  &  1.5163  &  5.1128 \\
   68.8220  & -56.2512  & -1.6139  &  3.3741 \\
    0.5237  & -1.1332 &  -29.9090  & -1.3689 \\
    5.1951  &  5.6889 &  -1.5590 & -25.5339  \end{array}  \right ] \\
K_2 & = \left [ \begin{array}{rrrr} 
   -4.0284  &  1.7614  &  1.8004  &  -0.1222 \\
    2.0483  &  -1.7097 &   -1.2430  &  0.3001 \\
    0.1910  &  -0.4545  &  -1.6370  & -0.2618 \\
    0.0854  &  0.0851 & -0.1907 &  -1.4347   \end{array} \right ] 
\end{align*}
were obtained, associated with $\theta = 5880.00 $; and the upper bounds $\delta \approx 0.63$ and $\delta_0 \approx 0.39$, ensuring the feasibility of disturbance $f(t)$ defined in \eqref{eq:f_VSS}. 

For a direct comparison, we set $K_L=0$ and use the same design
parameters, including $\alpha=0.75$. Solving the inner optimization
problem in \eqref{eq:optimization_problem} gives
\begin{align*}
K_1 & = \left [ \begin{array}{rrrr} 
  -19.3492 &  10.3055  &  0.7708  &  0.0423 \\
   10.3694 &  -8.6572  & -0.6291  &  0.1176 \\
    0.6148 &  -0.5496  & -5.0071  & -0.0313 \\
    0.0075 &   0.0781  & -0.0862  & -3.7462 \\
 \end{array}  \right ] \\
K_2 & = \left [ \begin{array}{rrrr} 
   -3.2604  &   1.4111  &  1.2198 &  -0.3533 \\
    1.6927  &  -1.3119  & -0.8297 &   0.1854 \\
    0.2837  &  -0.2416  & -1.5153 &   0.2393 \\
   -0.0974  &  -0.0610  &  0.1427 &  -1.0575 \\
 \end{array} \right ] 
\end{align*}
The norms of $K_1$ and $K_2$ are reduced by about $85\%$ and
$20\%$, respectively, relative to \cite{NGH:2024}. The proposed
design also yields slightly larger disturbance bounds,
$\delta\approx0.66$ and $\delta_0\approx0.41$, as computed from
\eqref{eq:delta} and \eqref{eq:delta0}. The guaranteed-cost bound \eqref{eq:perf_index} decreases from $\theta=5880.00$ to $\theta=732.22$, a reduction of approximately $87.5\%$.

\begin{figure}[t]
\begin{psfrags}
\epsfysize=7.0cm
\centerline{\epsfbox{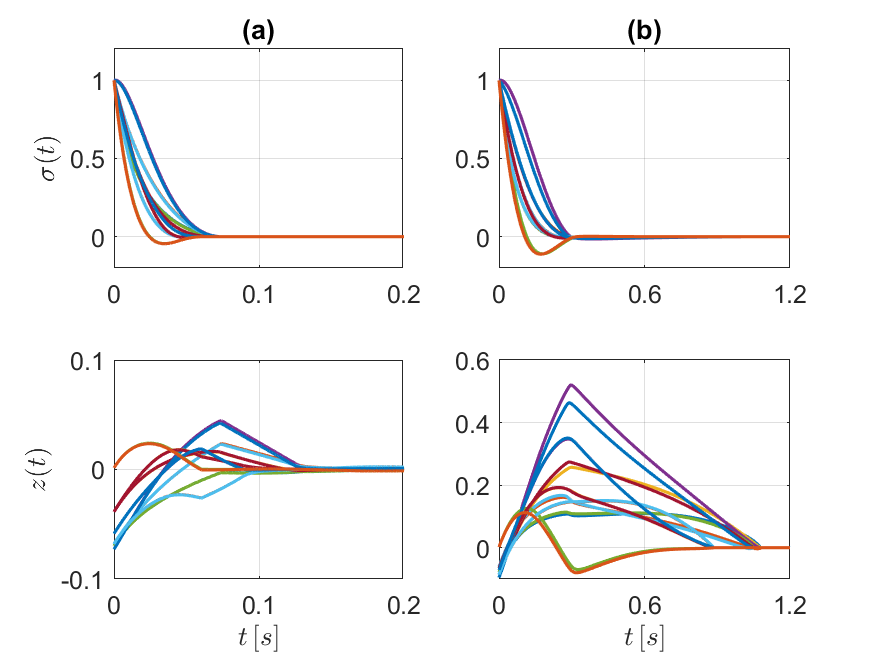}}
\caption{\label{fig01} Academic example: time evolution of the state variables over all vertices of $\mathbb{M}$: (a) previous formulation and (b) proposed formulation }
\end{psfrags}
\end{figure}

\begin{figure}[t]
\begin{psfrags}
\epsfysize=7.5cm
\centerline{\epsfbox{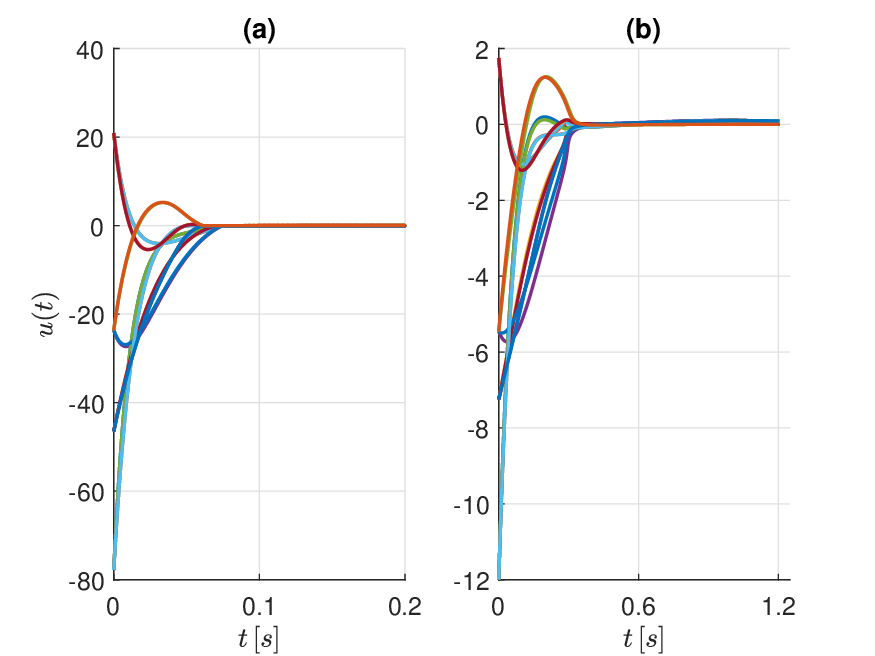}}
\caption{\label{fig02} Academic example: time evolution of the control variable  over all vertices of $\mathbb{M}$: (a) previous formulation and (b) proposed formulation  }
\end{psfrags}
\end{figure}

Figure \ref{fig01} shows the state variables, whereas Figure \ref{fig02} depicts the control inputs for both approaches over all vertices of $\mathbb{M}$ with $\alpha =0.75$. The proposed controller requires substantially less initial control effort than the controller in \cite{NGH:2024}, at the expense of a longer reaching time. This trade-off can be advantageous in practice, since excessively fast transients may demand control levels beyond actuator limitations, whereas a slower response can better accommodate physical constraints. 

For the proposed design, the line search selects $\alpha=0.5$,
lowering the guaranteed-cost bound by a further $6.07\%$ to
$\theta=687.75$. The state trajectories remain qualitatively similar
to those obtained with $\alpha=0.75$. The maximum reaching time
over the simulated vertices decreases from about $1.1$~s to
$0.9$~s, with a modest increase in the initial control demand.

\subsection{Omni-Directional Intelligent Navigator (ODIN)}

Now, we consider a practically motivated example based on the Omni-Directional Intelligent Navigator (ODIN), a near-spherical autonomous underwater vehicle studied in \cite{AAFK:2001}. The vehicle is equipped with four horizontal and four vertical thrusters. Here, we consider only the horizontal-plane dynamics at constant depth and neglect the nonlinear terms of the original model. Using the model and parameters reported in \cite{PS:2001}, the simplified dynamics are described by
\begin{equation}
    \label{eq:ODIN_dinamical_model}
    M_o \dot{\sigma}_o + D_o \sigma_o = \tau_o + \tau_d, \quad \tau_o = D_m u
\end{equation}
where
\begin{equation}
\sigma_o =
\begin{bmatrix}
v_x & v_y & w_z
\end{bmatrix}^{T}
\end{equation}
represents the velocity in body-fixed coordinates; $u \in \mathbb{R}^4$ is the control input generated by the four horizontal thrusters;  $\tau_d \in \mathbb{R}^3$ is the vector of the external disturbances; $\tau_o \in \mathbb{R}^3$ is the vector of the control forces and moments, $D_m \in \mathbb{R}^{3 \times 4}$ is the actuator distribution matrix given by 
\begin{equation}
    \label{eq:ODIN_distribution_matrix}
    D_m = \left[ \begin{array}{rrrr}
    s & -s & -s &  s\\
    s & s & -s & -s\\
    R_z & -R_z &  R_z & -R_z
    \end{array} \right]
\end{equation}
where  $s = \sin(\pi/4)$ and $R_z = \unit[0.508]{m}$  is the radial distance from the center of the vehicle to the horizontal thruster’s center. The inertia and linear hydrodynamic damping matrices are given by
\begin{equation}
M_o =
\begin{bmatrix}
m_t & 0 & 0\\
0 & m_t & 0\\
0 & 0 & I_z
\end{bmatrix}, \quad 
D_o=
\begin{bmatrix}
d_{t}  & 0 & 0\\
0 & d_{t} & 0\\
0 & 0 &  d_a
\end{bmatrix},
\end{equation}
where $m_t = \unit[187.3941]{kg}$ is the total mass, which includes the added hydrodynamic mass; $I_z = \unit[4.6290]{kg\,m^2}$ is the moment of inertia with respect to the vertical axis; $d_t =\unit[100]{N\,s/m}$ and $d_a = \unit[230]{N\,m\,s}$ are the translational and angular damping coefficients, respectively. Following \cite{SPA:2002} and \cite{QW:2019}, each horizontal thruster is subject to a saturation limit of $ \pm \unit[150]{N}$.

The control objective is to track the following time-varying reference velocities expressed in the body-fixed frame:
\begin{equation}
    \label{eq:sigma_d}
    \sigma_d = \left[ 
    \begin{array}{c}
         0.05\pi \cos(0.05\pi t) \ \unit{m/s}   \\
         -0.05\pi \sin(0.05\pi t) \ \unit{m/s} \\
          0.05\pi \ \unit{rad/s}
    \end{array} \right]
\end{equation}
Similar to \cite{QW:2019}, the external disturbances are chosen as
\begin{equation}
    \label{eq:tau_d}
    \tau_d = \left[
    \begin{array}{c}
          -10\sin(0.6t)\ \unit{N}  \\
         -9\sin(0.5t)\  \unit{N} \\
          -6\sin(0.1t)\ \unit{N\,m}
\end{array} \right] 
\end{equation}
The matrix $\mathcal{F} = {\rm diag}(1, \mathcal{F}_2, 1, \mathcal{F}_4)$ defines the actuator fault indices. It is assumed that $\mathcal{F}_2, \mathcal{F}_4 \in [0.8~1]$, accounting for possible degradation of the second and fourth thrusters, which may operate down to $80\%$ of their nominal capacity, while the remaining thrusters operate normally. 

Defining the tracking error $\sigma_e  = \sigma_o - \sigma_d$, the system can be described by \eqref{eq:main_system}, with 
\begin{align}
    \label{eq:H_ODIN} H &= -M_o^{-1} D_o  \in \mathbb{R}^{3 \times 3} \\
    \label{eq:B_ODIN} B & = M_o^{-1} D_m \mathcal{F} \in \mathbb{R}^{3 \times 4} \\
    \label{eq:f_ODIN} f & = M_o^{-1} \tau_d + H \sigma_d - \dot{\sigma}_d \in \mathbb{R}^3
\end{align}
It is straightforward to define the $N=4$ vertex matrices
\[
B_i = M_o^{-1} D_m \mathcal{F}_i,
\]
where
\begin{align*}
\mathcal{F}_1 & = \operatorname{diag}(1,1,1,1), \qquad
\mathcal{F}_2 = \operatorname{diag}(1,0.8,1,1), \\
\mathcal{F}_3 & = \operatorname{diag}(1,1,1,0.8), \qquad
\mathcal{F}_4 = \operatorname{diag}(1,0.8,1,0.8).
  \end{align*}
Therefore, for all admissible effectiveness levels of thrusters 2 and 4
in the interval $[0.8,1]$, the input matrix satisfies
$B \in \mathbb{B} := \operatorname{co}\{B_i\}_{i \in \mathbb{K}}.$ Furthermore, we have imposed the initial conditions $\sigma_e(0) = 0.05 \pi[1~1~1]^T$ and $\eta(0) =[ 0~0~0]^T$. 

The fault scenarios represented by $B_2$ and $B_3$ generate strong translation–yaw coupling, which is amplified by the relatively small yaw inertia $I_z$, so that a modest loss of thruster effectiveness produces a large undesirable yaw acceleration. Moreover, the couplings induced by $B_2$ and $B_3$ have opposite signs. Notably, even when linear damping is neglected, these adverse conditions render the LMI conditions proposed in \cite{GNH:2024,NGH:2024} infeasible. In contrast, the conditions proposed in this paper are substantially less conservative than previous LMI formulations and can provide a common robust MSTA gain for this challenging uncertainty set.

We first solve the control design problem setting $K_L = 0$. In this scenario, it can be verified that $\| f(0) \| \leq 7.805$ and $\| \dot{f} \| \leq 0.1403$. Selecting $\kappa = 7.75$, $\gamma = 7.2$ and the matrices $C = [275 I_{6}~0]^T \in \Rf^{10 \times 6}$ and $D = [0~I_4]^T \in \Rf^{10 \times 4}$ the outer minimization problem resulted in $\alpha=12.5$. This value was then fixed in \eqref{eq:optimization_problem}, yielding the optimal gains
\begin{align*}
K_1 & = \left [ \begin{array}{rrr} 
 -254.4978 & -254.4978 & -34.2037 \\
  925.8434 & -925.8491 &   5.3747 \\
  254.4938 &  254.4938 & -34.2085 \\
 -925.8482 &  925.8442 &   5.3730 \\
 \end{array}  \right ] \\
K_2 & = \left [ \begin{array}{rrr} 
 -121.4728 & -121.4728 & -10.4823 \\
  249.4473 & -249.4462 &   1.6465 \\
  121.4738 &  121.4738 & -10.4888 \\
 -249.4462 &  249.4473 &   1.6462 \\
 \end{array} \right ] 
\end{align*}
associated with $\theta = 2.2449e+07 $; and the upper bounds $\delta \approx 0.1404$ and $\delta_0 \approx 7.8329$ that are larger than the corresponding bounds required by the disturbance $f(t)$

\begin{figure}[t]
\begin{psfrags}
\epsfysize=7.0cm
\centerline{\epsfbox{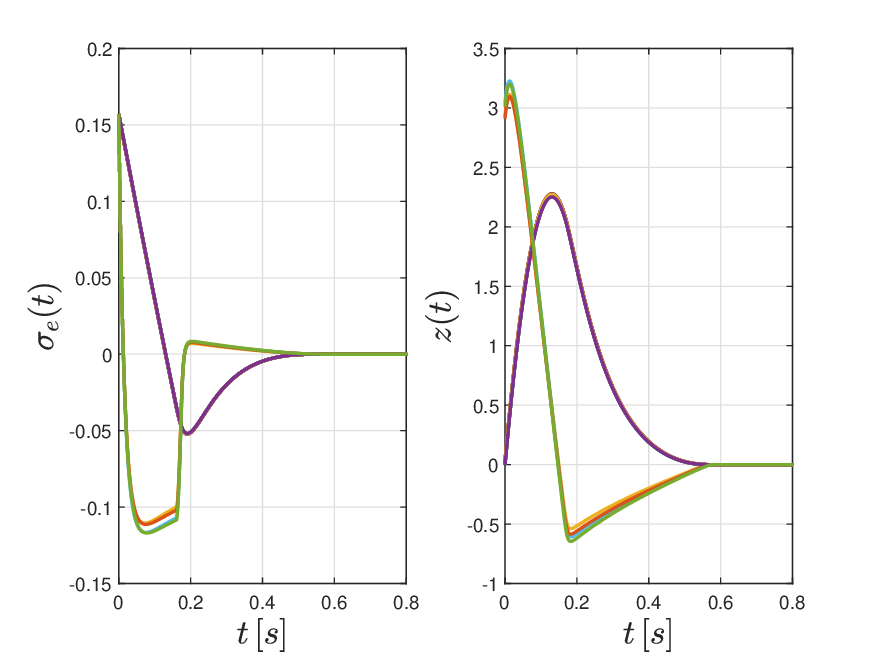}}
\caption{\label{fig03 } ODIN velocity control ($K_L = 0$): Time evolution of the state variables for all vertices of $\mathbb{M}$.}
\end{psfrags}
\end{figure}
\begin{figure}[t]
\begin{psfrags}
\epsfysize=7.5cm
\centerline{\epsfbox{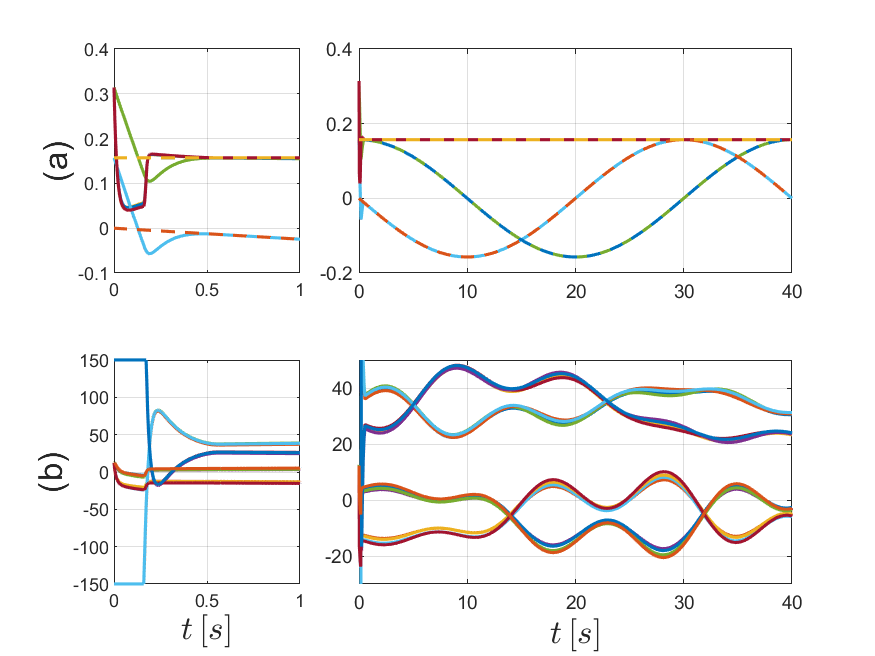}}
\caption{\label{fig04}  ODIN velocity control ($K_L = 0$): Time evolution for all vertices of $\mathbb{M}$: (a) vehicle velocities $\sigma_o(t)$ in solid lines and desired velocities $\sigma_d(t)$ in dashed lines;  (b) control signal $u(t)$.   }
\end{psfrags}
\end{figure}

As shown in Figure 3, the reaching time is approximately $\unit[0.5]{s} $. Figure 4 shows that the control signal remains saturated for about $\unit[0.2]{s}$, after which the control effort decreases significantly. When the actuator saturation is neglected, Thruster 1 would initially require approximately $-\unit[1200]{N}$, whereas Thruster 3 would demand nearly $\unit[1100]{N}$, with a reaching time of about $ \unit[0.60]{s} $. Although the unsaturated control exhibits large initial peaks, these are confined to a short time interval, and the resulting system responses remain similar to those obtained with actuator saturation.

The proposed formulation explicitly retains part of the linear dynamics in the stability conditions, allowing potentially stabilizing contributions of $H$ to be exploited. Nevertheless, this does not necessarily imply that preserving such contributions is the most advantageous design strategy, since the remaining bounds also depend on the magnitude of $H$. Thus, the auxiliary gain $K_L$ is employed here to reduce the norm of $H_L$, in order to satisfy the actuator constraints and reduce the initial control demand. Solving the optimization problem \eqref{eq:HL} yields
\begin{equation}
\label{eq:KL_ODIN}
K_L  = \left [ \begin{array}{rrr} 
   35.3553  &   35.3553 &  226.3780 \\
   -6.3147  &    6.3147 &   -0.0000 \\
  -35.3553  &  -35.3553 &  226.3780 \\
    6.3147  &   -6.3147 &   -0.0000 \\
 \end{array}  \right ] 
\end{equation}
Due to the uncertainty in the input matrix, $H_L$ is also uncertain and is characterized by the four corresponding vertices $ H_{Li} = H + B_i K_L$.

In this case, the auxiliary linear feedback is implemented as an inner loop using the vehicle velocity $\sigma_o$, rather than the tracking error $\sigma_e=\sigma_o-\sigma_d$.
Denoting by $u_{\mathrm{ST}}$ the generalized Super-Twisting component of the control law, we have
\begin{equation}
\label{eq:ODIN_inner}
u=K_L\sigma_o+u_{\mathrm{ST}}(\sigma_e,\eta).
\end{equation}
Consequently, the tracking-error dynamics become
\begin{align}
\label{eq:ODIN_error}
\dot{\sigma}_e
&=H_L\sigma_e+B u_{\mathrm{ST}}+f_L(t),
\\
\label{eq:ODIN_disturbance}
f_L(t)
&=M_o^{-1}\tau_d(t)+H_L\sigma_d(t) -\dot{\sigma}_d(t),
\end{align}
where $H_L=H+BK_L$. Thus, the resulting error dynamics
retain the structure considered in the theoretical analysis, but the disturbance now depends on $H_L$ rather than $H$. Since the auxiliary feedback is designed to minimize $\|H_L\|$, this implementation can significantly reduce the disturbance contribution associated with the reference trajectory. For the considered uncertainty set, the bound
on the initial disturbance decreases from
$\|f(0)\|\leq 7.8$ to $\|f_L(0)\|\leq 0.0728$ and the bound on its time derivative is slightly larger $\|\dot{f}_L \|\leq 0.1435$.
The subsequent MSTA design is therefore performed using
the corresponding bounds on $f_L$ and its time derivative.

Choosing $\kappa = 0.35$, $\gamma = 1.9$ and the matrices $C = [40 I_6~0]^T \in \Rf^{10 \times 6}$ and $D = [0~I_4]^T \in \Rf^{10 \times 4}$ the outer minimization problem resulted in $\alpha=0.5$. This value was then fixed in \eqref{eq:optimization_problem}, yielding the optimal gains
\begin{align*}
K_1 & = \left [ \begin{array}{rrr} 
 -134.7305 & -134.7305  &  2.2526  \\
  915.9280 & -916.5740  &  2.4019  \\
  136.2055 &  136.2055  & -24.9106 \\
 -916.5739 &  915.9282  &  2.4016 
 \end{array}  \right ] \\
K_2 & = \left [ \begin{array}{rrr}
  -28.1220  & -28.1220  & 15.6157  \\
  133.9916  & -134.5344 &  1.2806  \\
   29.3523  & 29.3523   & -23.6555 \\
 -134.5343  & 133.9917  &  1.2802  \end{array} \right ] 
\end{align*}
associated with $\theta = 36645.59$; and the upper bounds $\delta \approx 0.1509$ and $\delta_0 \approx 0.1004$, which are larger than the corresponding disturbance bounds. 

\begin{figure}[t]
\begin{psfrags}
\epsfysize=7.0cm
\centerline{\epsfbox{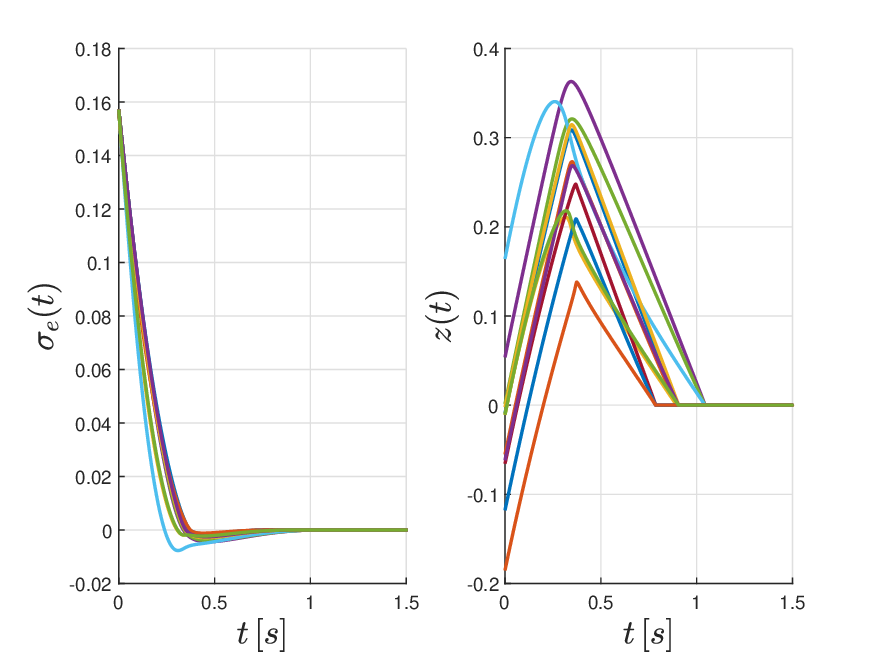}}
\caption{\label{fig05} ODIN velocity control with $K_L$ given by \eqref{eq:KL_ODIN}: Time evolution of the state variables for all vertices of $\mathbb{M}$.}
\end{psfrags}
\end{figure}

In this case, Figure~\ref{fig05} shows a wider variation in the system response across the uncertainty vertices. The reaching time ranges from about $\unit[0.8]{s}$ to $\unit[1.1]{s}$. Although the convergence is slower than in the previous case, the resulting transient is well suited to the physical constraints of the actual system. 

\begin{figure}[t]
\begin{psfrags}
\epsfysize=7.5cm
\centerline{\epsfbox{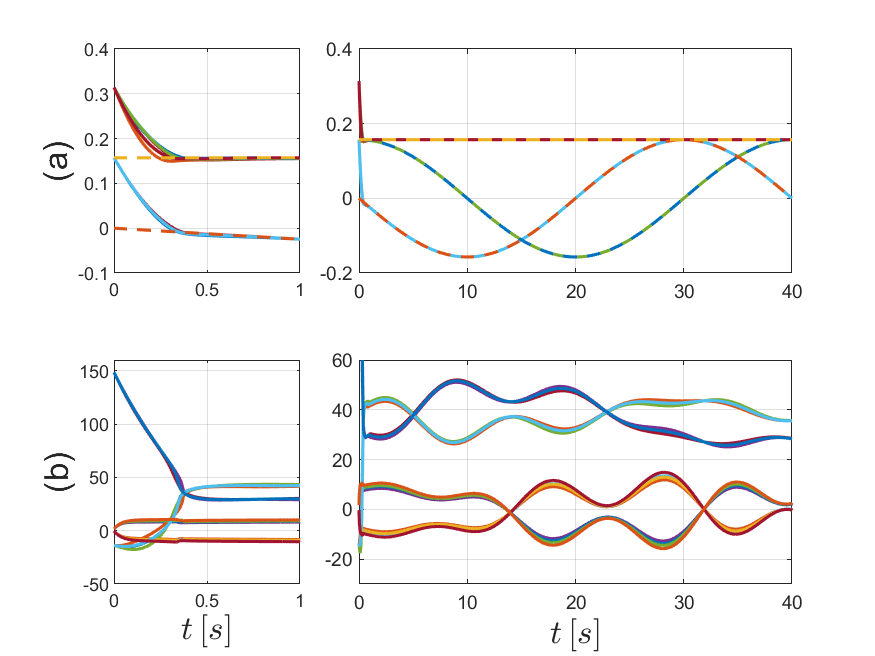}}
\caption{\label{fig06}  ODIN velocity control with $K_L$ given by \eqref{eq:KL_ODIN}: Time evolution for all vertices of $\mathbb{M}$: (a) vehicle velocities $\sigma_o(t)$ in solid lines and desired velocities $\sigma_d(t)$ in dashed lines;  (b) control signal $u(t)$.   }
\end{psfrags}
\end{figure}

Figure~\ref{fig06} shows that the initial control effort no longer exceeds the prescribed actuator limits and the control effort in steady state is slightly larger than before due to the inclusion of the linear term associated with $K_L$.   

One of the main objectives of this work is to provide greater flexibility in balancing transient performance against control effort. When LMI feasibility can only be achieved with excessively large gains, this flexibility is significantly reduced, since the controller is forced to produce a fast transient regardless of whether such a response is desirable or compatible with the actuator capabilities. In extreme cases, the resulting control action may even induce motions that are unrealistic for the physical system. By reducing the conservatism of the design conditions the proposed formulation helps recover part of this design flexibility.


\section{CONCLUSIONS}

This paper has developed less conservative LMI-based conditions for the robust design of the generalized Multivariable Super-Twisting Algorithm with uncertain state and input matrices. By separating the linear and nonlinear contributions to the Lyapunov derivative, improved matrix bounds were obtained through a Householder-based design. An analytical comparison established that the proposed conditions dominate the previous formulation, preserving its feasibility and guaranteed-cost certificates. An additional linear state-feedback term was introduced to provide greater flexibility in controller design.
The benefit is qualitative as well as quantitative. Indeed, the first example illustrates substantial reductions in the guaranteed-cost bound and the control gains. Furthermore, the ODIN underwater vehicle example showed that the proposed conditions can recover feasibility under challenging actuator uncertainties, while the additional linear feedback effectively reduces initial control demands. Possible directions for future research include the explicit incorporation of actuator constraints into the LMI-based synthesis and the extension to Euler--Lagrange systems with Coriolis and centrifugal nonlinearities.

\section*{ACKNOWLEDGMENT}

The authors would like to thank CAPES/Brazil under grant Finance Code 001, FAPERJ/Rio de Janeiro under grant E-26/204.669/2024, and CNPq/Brazil for partial financial support. 

\vspace{3mm}

\balance 

\noindent\textbf{Declaration of Generative AI Use}

\vspace{2mm}

\noindent During the preparation of this manuscript, the authors used ChatGPT (OpenAI) and Claude (Anthropic) to assist with language refinement, manuscript style, and consistency checks of mathematical derivations. All AI-assisted suggestions were critically evaluated by the authors, who take full responsibility for the mathematical derivations, numerical results, and scientific content of the manuscript.

\section*{Conflict of interest}

The authors declare no potential conflict of interest.

\bibliographystyle{ieeetr}
\bibliography{improved_GMSTA}

\begin{thebibliography}{10}

\bibitem{U:1992}
V.~I. Utkin, {\em Sliding Modes in Control and Optimization}.
\newblock Berlin: Springer-Verlag, 1992.

\bibitem{SEFL:2014}
Y.~Shtessel, C.~Edwards, L.~Fridman, and A.~Levant, {\em Sliding Mode Control and Observation}.
\newblock New York: Springer, 2014.

\bibitem{Levant:1993}
A.~Levant, ``Sliding order and sliding accuracy in sliding mode control,'' {\em International Journal of Control}, vol.~58, no.~6, pp.~1247--1263, 1993.

\bibitem{Moreno:2009}
J.~A. Moreno, ``A linear framework for the robust stability analysis of a generalized super-twisting algorithm,'' in {\em 6th International Conference on Electrical Engineering, Computing Science and Automatic Control (CCE)}, pp.~12--17, IEEE, 2009.

\bibitem{SeeberHorn2019}
R.~Seeber and M.~Horn, ``Optimal lyapunov-based reaching time bounds for the super-twisting algorithm,'' {\em IEEE Control Systems Letters}, vol.~3, no.~4, pp.~924--929, 2019.

\bibitem{CMGP:2022}
A.~Colotti, D.~Monnet, A.~Goldsztejn, and F.~Plestan, ``New convergence conditions for the super twisting algorithm with uncertain input gain,'' {\em Automatica}, vol.~143, p.~110423, 2022.

\bibitem{MorenoMercado2026}
J.~A. Moreno and A.~Mercado-Uribe, ``High-order sliding-mode control for {MIMO} systems,'' {\em International Journal of Robust and Nonlinear Control}, 2026.

\bibitem{CoutinhoEtAl2026}
P.~H.~S. Coutinho, I.~Bessa, V.~H.~P. Rodrigues, and T.~R. Oliveira, ``Systematic {LMI} approaches to design multivariable sliding mode controllers for uncertain systems,'' {\em Automatica}, vol.~185, p.~112747, 2026.

\bibitem{GNH:2026IJRNC}
J.~C. Geromel, E.~V.~L. Nunes, and L.~Hsu, ``Robust multivariable sliding mode control design for minimum estimated reaching time---fully and over-actuated systems,'' {\em International Journal of Robust and Nonlinear Control}, 2026.

\bibitem{NE:2014}
I.~Nagesh and C.~Edwards, ``A multivariable super-twisting sliding mode approach,'' {\em Automatica}, vol.~50, no.~3, pp.~984--988, 2014.

\bibitem{VNH:2016}
P.~V. N.~M. Vidal, E.~V.~L. Nunes, and L.~Hsu, ``Multivariable super-twisting algorithm for a class of systems with uncertain input matrix,'' in {\em 2016 American Control Conference (ACC)}, pp.~7201--7206, 2016.

\bibitem{KNH:2019}
T.~A. Keijock, E.~V.~L. Nunes, and L.~Hsu, ``On the fragility of multivariable super-twisting algorithm for non-symmetric uncertain input matrix,'' in {\em 2019 IEEE 58th Conference on Decision and Control (CDC)}, pp.~7857--7862, 2019.

\bibitem{MROF:2022}
J.~A. Moreno, H.~Rios, L.~Ovalle, and L.~Fridman, ``Multivariable super-twisting algorithm for systems with uncertain input matrix and perturbations,'' {\em IEEE Transactions on Automatic Control}, vol.~67, no.~12, pp.~6716--6722, 2022.

\bibitem{MGM:2024}
J.~A. Moreno and J.~F. García-Mathey, ``Mimo super-twisting controller using a passivity-based design,'' {\em Journal of the Franklin Institute}, vol.~361, no.~17, p.~107296, 2024.

\bibitem{GNH:2024}
J.~C. Geromel, E.~V.~L. Nunes, and L.~Hsu, ``Lmi-based robust multivariable super-twisting algorithm design,'' {\em IEEE Transactions on Automatic Control}, vol.~69, no.~7, pp.~4844--4850, 2024.

\bibitem{NGH:2024}
E.~V.~L. Nunes, J.~C. Geromel, and L.~Hsu, ``Lmi-based robust multivariable super-twisting algorithm design for a class of linear systems,'' in {\em 17th International Workshop on Variable Structure Systems (VSS)}, pp.~196 -- 201, 2024.

\bibitem{GNH:2026}
J.~C. Geromel, E.~V.~L. Nunes, and L.~Hsu, ``Multivariable generalized super-twisting algorithm robust control of linear time-invariant systems,'' {\em Automatica}, vol.~185, p.~112786, MAR 2026.

\bibitem{F:88}
A.~F. Filippov, {\em Differential Equations with Discontinuous Righthand Sides}.
\newblock Dordrecht, The Netherlands: Kluwer Academic Publishers, 1988.

\bibitem{MO:2008}
J.~A. Moreno and M.~Osorio, ``A lyapunov approach to second-order sliding mode controllers and observers,'' in {\em 47th IEEE Conference on Decision and Control}, (Cancun, Mexico), pp.~2856--2861, 2008.

\bibitem{GHN:2024}
J.~C. Geromel, L.~Hsu, and E.~V.~L. Nunes, ``On multivariable super-twisting algorithm reaching time assessment,'' {\em IEEE Transactions on Automatic Control}, vol.~69, no.~11, p.~7972 – 7979, 2024.

\bibitem{AAFK:2001}
O.~Aamo, M.~Arcak, T.~Fossen, and P.~Kokotovic, ``Global output tracking control of a class of euler-lagrange systems with monotonic non-linearities in the velocities,'' {\em International Journal of Control}, vol.~74, no.~7, pp.~649--658, 2001.

\bibitem{PS:2001}
T.~Podder and N.~Sarkar, ``Fault-tolerant control of an autonomous underwater vehicle under thruster redundancy,'' {\em Robotics and Autonomous Systems}, vol.~34, no.~1, pp.~39--52, 2001.

\bibitem{SPA:2002}
N.~Sarkar, T.~Podder, and G.~Antonelli, ``Fault-accommodating thruster force allocation of an {AUV} considering thruster redundancy and saturation,'' {\em IEEE Transactions on Robotics and Automation}, vol.~18, no.~2, pp.~223--233, 2002.

\bibitem{QW:2019}
L.~Qiao and W.~Zhang, ``Double-loop integral terminal sliding mode tracking control for uuvs with adaptive dynamic compensation of uncertainties and disturbances,'' {\em IEEE Journal of Oceanic Engineering}, vol.~44, no.~1, pp.~29--53, 2019.

\end{thebibliography}

\end{document}